# Dynamic Security Assessment of the Slovenian Electric Power System

Matjaz SKRLEC
*University of Ljubljana*
*Faculty of Electrical Engineering*
Ljubljana, Slovenia
Matjaz.Skrlec@fe.uni-lj.si

Jernej LASNIK
*ELES*
*ELES*
Ljubljana, Slovenia
Jernej.Lasnik@Eles.si

Urban RUDEZ
*University of Ljubljana*
*Faculty of electrical Engineering*
Ljubljana, Slovenia
Urban.Rudez@fe.uni-lj.si

***Abstract*— The increasing penetration of dispersed and often unpredictable renewable energy sources, combined with the stochastic behaviour of electricity markets, poses daily challenges to the stability of modern electric power systems. This paper addresses this issue by presenting a dynamic security assessment of the Slovenian electric power system, with a focus on its dynamic stability properties. The proposed tool gathers information about arbitrary, including real-time, operational states of the power system and feeds this data into a specially developed model. The model's structure and the steps required to ensure an accurate representation of the real network are outlined. Using this model, key indices relevant for transient, frequency, and small signal stability are calculated. These indices provide a comprehensive assessment of the system's ability to maintain stability under various operating conditions and disturbances. Results are displayed in an intuitive graphic, giving system operator clear insights into the system's dynamic stability. A specific use case is analysed to demonstrate the tool's capabilities, including the time required from data acquisition to the graphical presentation of results. Preliminary results indicate promising potential for real-time dynamic stability assessment, with ongoing efforts to optimize and accelerate the process for practical deployment.**

***Keywords—dynamic stability assessment, transient stability, frequency stability, small signal stability, stability index***

## I. Introduction

Over the past few years, we have without a doubt felt a reform of the electric power system (EPS) due to our society’s sustainability efforts. The centralised and controllable production of electrical energy via conventional power plants that was transmitted over transmission lines to its end users, is being gradually replaced by the dispersed and often unpredictable production with renewable energy sources. This, combined with the stochastic operation of the electricity market and the ever-increasing consumption of electrical energy due to electrification of transportation and heating sectors, has increased the probability of instability occurring in the EPS, which can been confirmed with numerous outages in the European interconnection ([1], [2], [3], [4], [5]). The Slovenian national combined transmission and distribution system operator (CTDSO) ELES has been aware of these challenges, which is why they launched an initiative called *stability management*, where they tackle stability related challenges lying ahead of them. One of the stability management goals is to develop a tool that monitors dynamic stability of the Slovenian EPS in real time. The development of a dynamic stability assessment (DSA) tool is a joint effort of several national research institutions, whereas in this paper University of Ljubljana perspective is presented.

This work was funded by the Slovenian Research and Innovation Agency through the research program Electric Power Systems No. P2-0356 and project Artificial intelligence based real-time power system stability assessment (AI–ASSIST), L2-50053.

This work was supported by the EU Horizon project “TwinEU”, with Grant agreement ID: 101136119. This paper reflects only the author’s views and the European Commission is not responsible for any use that may be made of the information contained therein.

## II. Electric Power System Model

The classical approach to DSA involves running numerous simulations either sequentially (slower) or in parallel (faster) using appropriate dynamic EPS models that sufficiently well describe the EPS response to different kinds of events. The computing time and accuracy of this approach depend on the detail of modelling, the number of elements used and the extent of the EPS model. Using a small and approximate model would give quick, but inadequate results, whereas using a large and detailed model would give accurate results, with the cost of a long computation time, meaning that the assessment of dynamic security can’t be executed in a timely manner.

The Slovenian EPS is an integral part of the larger continental European (CE) interconnection, which means that its dynamic behaviour is subject to the dynamic properties of the entire system. Although this being generally true, elements electrically closer to the Slovenian EPS have a stronger impact on its dynamic behaviour than those further away. The DSA tool under development utilizes a model that originates from a detailed dynamic model of the Slovenian EPS and an approximate steady-state model of its surroundings, i.e. neighbouring countries. The limited size of the modelled network warrants that the simulations used for DSA give accurate results, without causing extremely long computation time. Based on our experiences [6], this turns out as a good compromise. At the same time, we are aware that by covering a limited geographical area certain phenomenon simply cannot be observed (e.g. interarea oscillations). Since we consider interarea oscillations as an issue more relevant to the work conducted within ENTSO-E bodies and less critical from the perspective of ensuring the internal stability of a small country's network in the middle of Europe, we have deliberately acknowledged the limitations of the model.

To ensure targeted functionalities of the DSA, a *model creation Python script* was developed, that automatically generates the model. The input to this procedure includes several sources, most importantly a detailed dynamic model of Slovenian’s network and simplified steady-state model of the observability area. The extent of the two input models and the procedures necessary for obtaining operational fully dynamic model are presented in the following subchapters. The task flow corresponding to the script is graphically presented in Fig. 1, whereas a high-level description of individual tasks is provided in the following subsections.

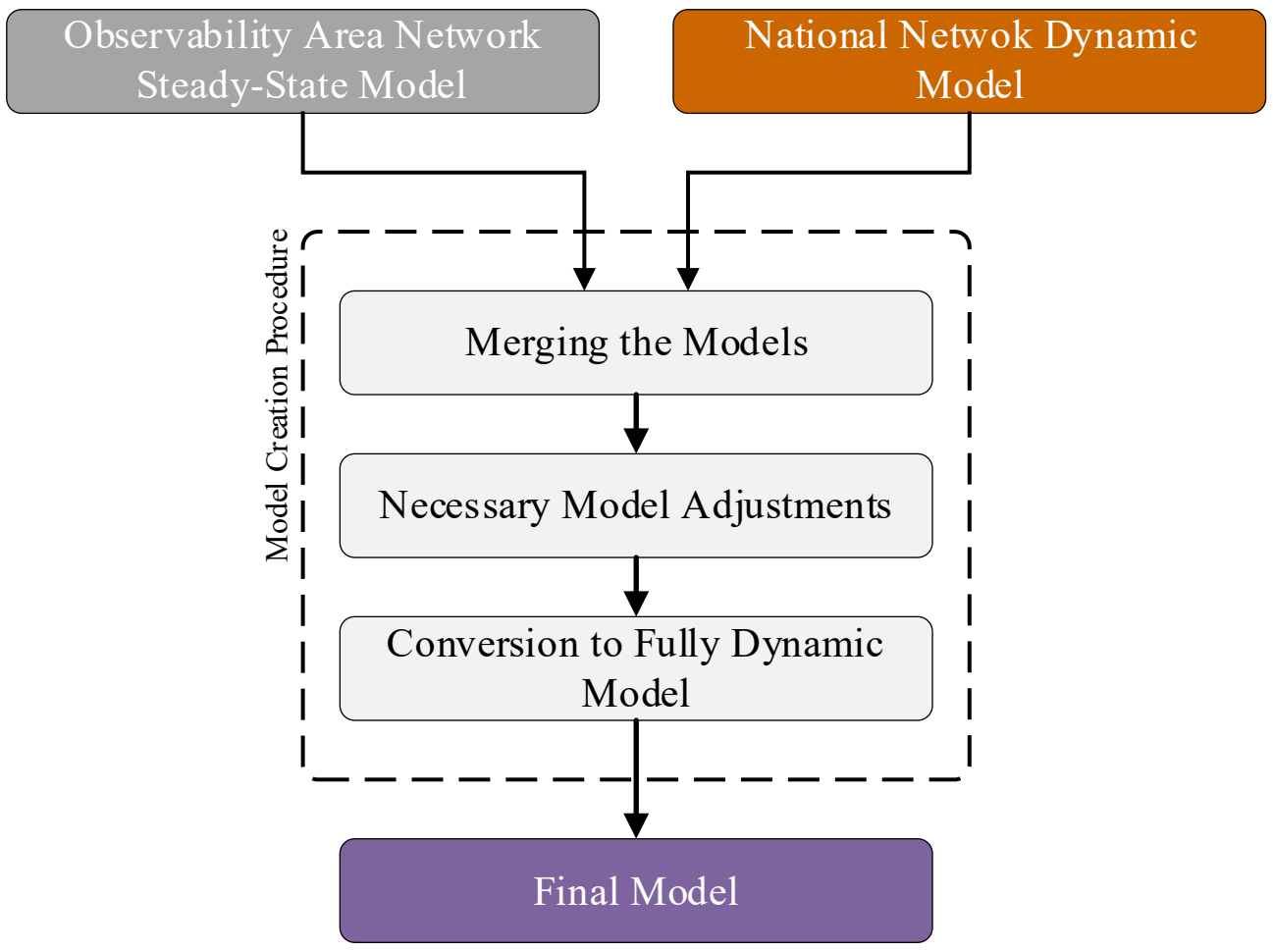

Fig. 1. Task flow of the model creation procedure

## *A. National Network Dynamic Model*

The dynamic model of the Slovenian EPS is provided and verified by ELES. ELES is therefore considered as the overseer/caretaker of the model, responsible for maintaining its accuracy and ensuring it remains up to date, reflecting the current state of the power grid. The model is provided in a DIgSILENT PowerFactory format (*.pfd) and encompasses the 400, 220 and 110 kV transmission grids, all power plants above 5 MW of rated active power, compensation and Flexible AC Transmission System (FACTS) devices connected to the high voltage (HV) grid and the equivalent consumption elements in included substations. The outer limits of the model include tie lines, terminated with imaginary border nodes, to which imaginary synchronous generators and loads are connected to ensure appropriate steady-state power flow conditions on the model perimeter.

## *B. Observability Area Network Steady-State Model*

As already mentioned, to reproduce appropriate dynamic response of the Slovenian EPS, the national model from section II.*A* needs to be extended to include certain portions of neighbouring power systems. For this purpose, we decided to use another model overseen by ELES but this time, without any dynamic properties. A so-called *observability area* model originates from the energy management system (EMS) and is intended purely for static (steady state) calculations. This model is exported in the PSS/E (.raw file) format and subsequently converted to the .pfd format. It provides basic information on 400 and 220 kV transmission grids of Slovenia, Croatia, Bosnia and Herzegovina, Austria, a large part of Hungary, a large part of Italy and a small part of Switzerland, as can be seen in Fig. 2. Generation, consumption and compensation elements are presented with simplified models of synchronous generators, loads and shunt impedances respectively, connected directly to the HV transmission grid. Similarly to the Slovenian model from Section II.*A* and with the same objective, the Continental Europe (CE) synchronous area outside the depicted perimeter is considered by equivalent nodes, to which substitute synchronous generators are connected.

## *C. Merging the Models*

To ensure the accurate DSA, a *model merging Python script* that automatically merges the Slovenian network dynamic model (section II.*A*) and the observability area network steady-state model (section II.*B*) had to be developed. We consider the Slovenian HV tie lines connections to the rest of ENTSO-E as good merging points, as they are present in both models.

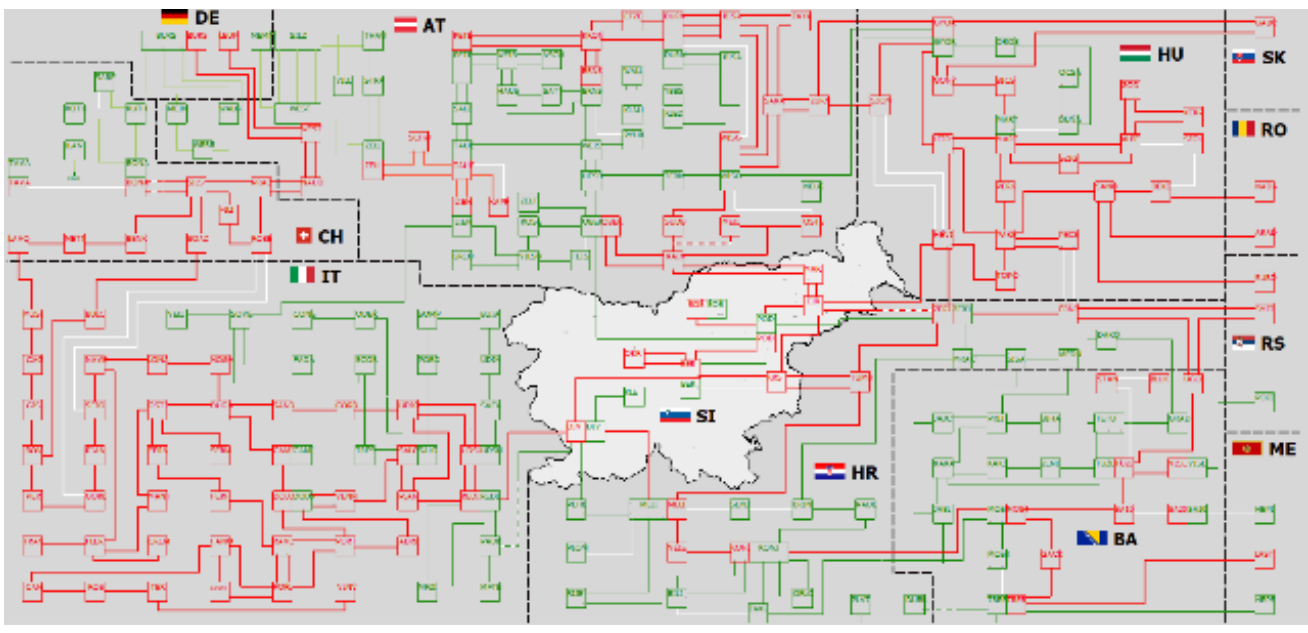

Fig. 2. Extent of the observability area model (this EMS snapshot is a courtesy of ELES and included with their permission)

First, the Slovenian network is removed from the observability area steady-state model and replaced by the detailed dynamic model. During this process, the equivalent elements on the Slovenian dynamic model perimeter must be removed since they no longer serve their original purpose. The task flow of the script is depicted in Fig. 3.

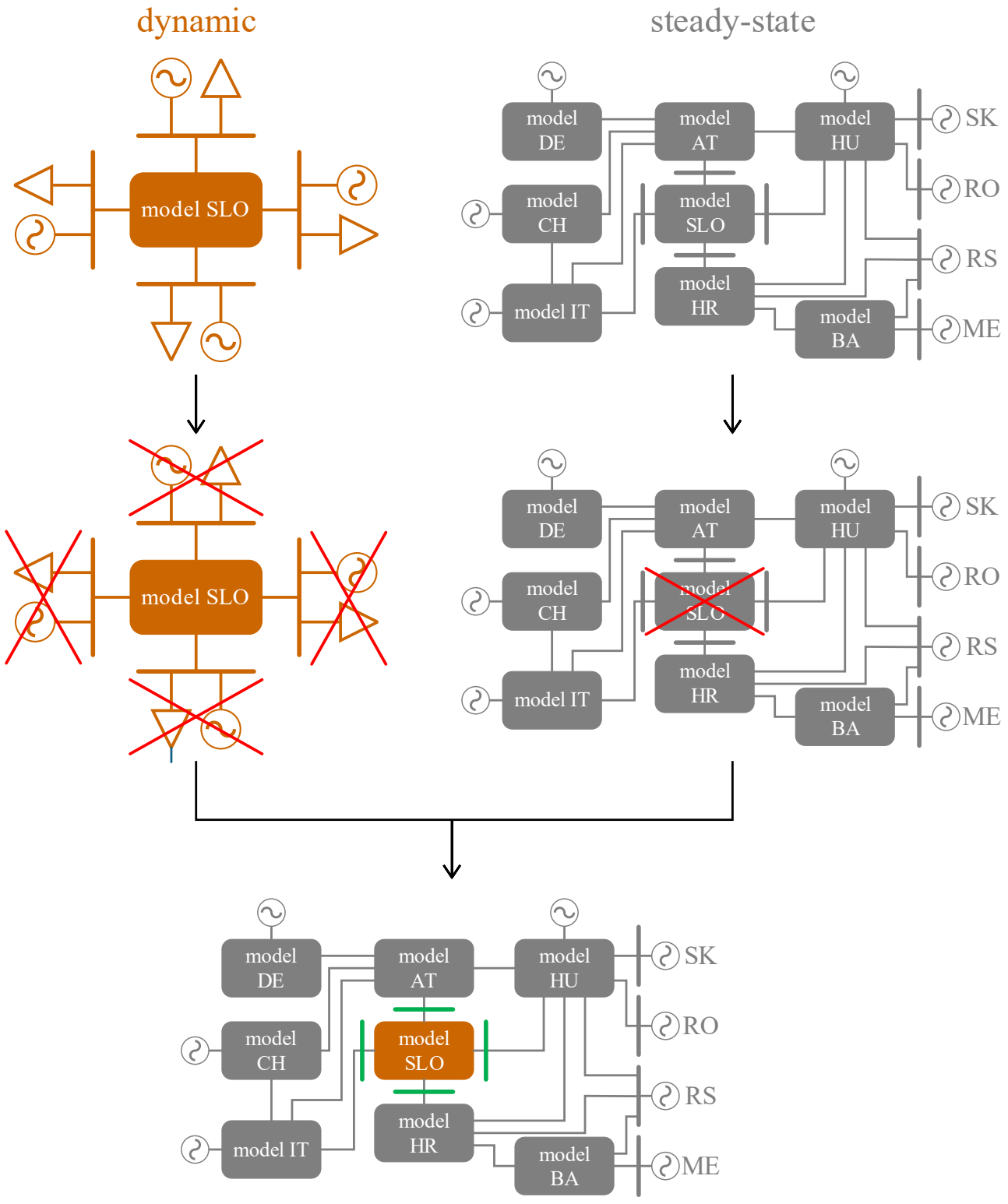

Fig. 3. Task flow for model merging procedure

## *D. Necessary Model Adjustments*

EMS employs a state estimator for obtaining the best possible guess of the state of power system, based on the available measurement data. Measurements from neighbouring countries are usually of low quality, which is why state estimator data is less reliable there. To strike a balance between state estimation process robustness and accuracy, calculated generator setpoints in neighbouring countries are allowed to exceed rated power or even to operate at negative active power. From the dynamic-simulation initialization point of view, this is unacceptable. To avoid the issue, a procedure was put in place for setting the powers of all generators suffering from this problem inside their allowable operational range. A side effect of this measure is of course an incorrect power flow. To neutralize the negative impact on power flow, the script also adds shunt impedance elements to the corresponding generator nodes that compensates the power offset imposed to generator by the *model adjustment Python script*.

### *E. Conversion to Fully Dynamic Model*

After model adjustments from section II.*D* are finalized, we are dealing with a topologically well-built model, in which only the part within Slovenian borders contains dynamic models and data. This is why the next step is to upgrade models of machines in neighbouring countries with dynamic data. In addition, they need to be equipped with a governor and excitation controller. Due to the lack of data, a decision has been reached to use generic data for the machines and their controllers, based on the recommendations in [7] and [8]. When it comes to equivalent machines on the observability area perimeter representing a whole fleet of European power plants, we decided to consider them as thermal power plants. In Table I, types of applied governor and excitation controllers are listed, corresponding to different generating unit types.

TABLE I. Types of Applied Governors and Excitation Controllers in the Observability Area Model

| Unit Types | Governor | Excitation Controller |
| --- | --- | --- |
| Gas | GAST | ST1A |
| Nuclear | TGOV1 | ST7B |
| Steam | TGOV1 | ST4B |
| Hydro | IEEE_Hydro1 | AC6A |
| Border node | IEEE_Steam1 | ST4B |

## III. Dynamic Security Assessment

### *A. Design*

The entire process behind the DSA tool can be split into five equally important stages. These stages are graphically depicted in Fig. 4 and briefly described below:

*1) Steady-state data acquisition:* Steady-state information of the EPS under specific operating conditions is gathered from the EMS.

*2) Fully dynamic model preparation:* The steady state setpoints are imposed to both models (sections II.*A* and II.*B*). The two models are merged (section II.*C*), necessary adjustments are made (section II.*D*) and a conversion to a fully dynamic model (section II.*E*) is executed.

*3) Validation of steady-state conditions:* A power flow calculation of the fully dynamic model is executed. The results of the calculation are compared to SCADA data. If the difference is outside a predefined margin, further processes are stopped, and the model needs to be looked at by specialists.

*4) Assessment of dynamic properties:* Various dynamic simulations (time domain and modal analysis) are executed, and dynamic stability indices are calculated.

*5) Display of dynamic properties:* The dynamic stability indices are displayed in a specially designed graphic, showing which parts of the EPS are exposed to various potential levels of instability.

### *B. Stability Indices*

In this paper, we will refer to three out of many types of dynamic stability [9], namely transient stability (TS), frequency stability (FS) and small signal stability (SSS). It is important that the results of the stability assessment process are displayed in an intuitive and easy to understand manner, so that the power system operator is aware of the EPS conditions on the one hand but not overwhelmed by the amount of information presented on the other hand. A good way to do that is to condense results of the dynamic simulations into few numerical values (indices) and to only display the most important ones. Detailed underlying information can be reached afterwards on demand.

*1) TS index:* Critical clearing time (CCT) was chosen to indicate TS. Longer CCTs are related to more stable whereas shorter CCTs to less stable operating scenarios. CCT is tied to a contingency in a specific location and with a specific duration. The first synchronous generator that loses synchronism with the remaining EPS can be deemed as the critical element from TS point of view.

*2) FS indices:* Frequency stability is related to EPS frequency response following a power imbalance incident. Minimum and/or maximum detected frequency during the response, minimum and/or maximum rato-of-change-of-frequency (RoCoF) and frequency-stability margin ([10], [11]) of individual synchronous generators were chosen to indicate FS. Even though each index presents a different FS aspect, all of them can be tied to a specific event (usually the outage of a bigger power plant or load). The numerical value of each index indicates the severity of potential frequency instability. E.g. the lower the minimum frequency, the more critical the underlying conditions.

*3) SSS index:* Relative damping of oscillatory electromechanical modes was chosen to indicate SSS. Mode shapes relate to mode observability (right eigenvectors) and determine the relations of electromechanical oscillations (phase and amplitudes) of involved synchronous generators during individual oscillation. Due to utilized model limitations, we were focused only on local oscillations, leaving regional and inter-area oscillations for further phases of the project in which we plan to involve ENTSO-E dynamic model [12].

## IV. Use Case: Stability of the Slovenian Power System

For the representative use case, we selected to analyse the stability of the Slovenian EPS under operational state from 11th July 2024 at 06:00. At that time 37 synchronous generators within Slovenian EPS and 70 synchronous generators surrounding Slovenian EPS were in operation.

When calculating *TS* assessment two types of contingencies were considered: *i*) symmetric three phase transient faults on substation terminals and *ii*) symmetric three phase faults on transmission lines that are cleared by line tripping.

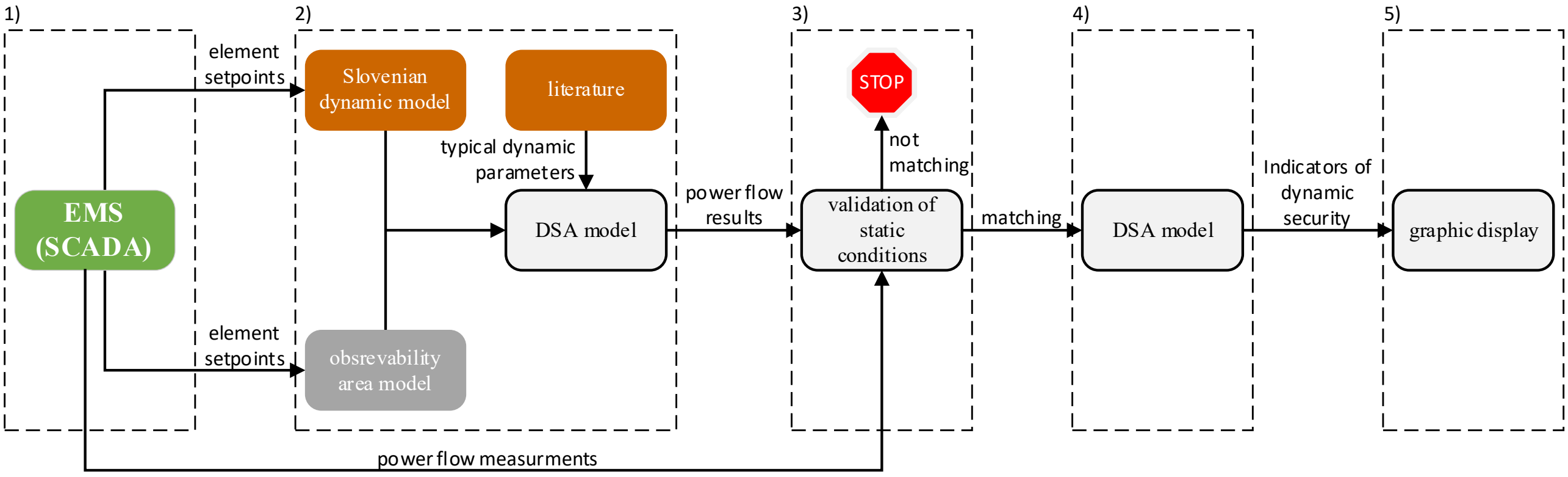

Fig. 4. A graphical representation of the design of the dynamic security assessment tool under development

We have three separate strategies in place for obtaining CCTs for differently placed faults within the network:

- Strategy #1 – obtain CCTs for faults, placed on the generator terminals,
- Strategy #2 – obtain CCTs for faults either placed on the generator terminals or on transmission lines connecting the generator terminals to neighbouring substations,
- Strategy #3 – obtain CCTs for faults initially placed on the generator terminals and afterwards gradually relocated to substations away from the respective generator until CCT becomes larger than a specified threshold (specifically, requirement for a second stage of distance protection).

*When calculating FS,* a six-stage low frequency demand disconnection scheme determined by national grid code [13] was considered. Sequential single trips of all operational generators in Slovenia were simulated and rotor speed of machines remaining in operation were recorded.

*When calculating SSS,* the QR method for modal analysis was used. Only electromechanical oscillatory modes with a real part between -10 and 0 rad/s and an imaginary part between 0.5 and 3 Hz were recorded. Clearly, due to model size, we were not interested in interarea oscillations, which usually exhibit frequencies below 0.5 Hz.

The calculations were run on a personal computer with an Intel® Core™ i7-13700H processor, an NVIDIA RTX A1000 6GB GPU and 32 GB 5600 MT/s RAM.

The time it took to execute the main dynamic security assessment steps, as well as the total times from data acquisition to display of dynamic security is presented in Table II. It can be observed that the total time from data acquisition until display of dynamic security can vastly differ, depending on what strategy of TS calculation is used. When employing strategies #2 and #3, the amount of time domain simulations increases, which in turn increases the total execution times of DSA. If the intended use of the DSA tool is to display dynamic security in real time, strategy #1 would be most appropriate, as it is the fastest to calculate. The drawback when deploying this strategy would be the incomplete information about transient stability, as there may be some undetected fault scenarios.

TABLE II. DYNAMIC SECURITY ASSESSMENT EXECUTION TIMES

| **DSA Tool Step** | **Execution time** |
| --- | --- |
| Static data acquisition | 2-10 s |
| Dynamic model preparation | 34 s |
| Validation of static conditions | 3 s |
| Calculation of TS (Strategy #1) | 13 min 3 s |
| Calculation of TS (Strategy #2) | 39 min 3 s |
| Calculation of TS (Strategy #3) | 1 h 30 min 23 s |
| FS assessment | 4 min 30 s |
| SSS assessment | 38 s |
| Display of dynamic security | 5 s |
| **Total (Employing TS strategy #1)** | 19 min 3 s |
| **Total (Employing TS strategy #2)** | 45 min 3 s |
| **Total (Employing TS strategy #3)** | 1 h 36 min 23 s |

The current concept of graphical display of the three stability assessments are presented in Fig. 5-7.

The TS assessment graphic in Fig. 5 displays information given when TS strategy #3 is used. On the horizontal axis operational machines are listed while on the vertical axis the fault clearing times are listed in the ascending order. If a machine is found most critical for multiple faults, a range of clearing times spanning from the lowest (CCT, depicted with solid black curve) to the highest values are presented. Based on the clearing times values, the vertical axis is separated into three different ranges. Clearing times with an alarming value (<150 ms) are coloured red, clearing times with a warning value (>150 ms and <800 ms) are coloured yellow and clearing times with a safe value (>800 ms) are coloured green. The thresholds 150 ms and 800 ms were chosen based on zone 1 and zone 2 of distance protection time requirements.

Due to several FS indices, FS results are presented with three graphs rather than one, as can be seen in Fig. 6. On the horizontal axis the machines are listed, while on the vertical axis *RoCoF*, frequency and frequency margin are listed respectively. While the cases with the most critical values are depicted with dots, the rest of the cases are captured with the shaded area, to visualize the possible range of values that can occur.

On the horizontal axis of the SSS assessment graphic in Fig. 7 the generators participating in a particular oscillatory mode are listed, while on the vertical axis the relative damping of oscillatory modes is provided. Mode shape elements of individual machines are represented by bubbles of different sizes, depending on each machine’s involvement. Those mode shape elements corresponding to the same mode can be found on the same vertical level. Similar colour coding as in the TS case is used, so the oscillatory modes are separated into alarming, warning and safe groups, whether their relative damping is below, between or above 3 and 5 %.

The names of the machines were anonymised for data safety purposes.

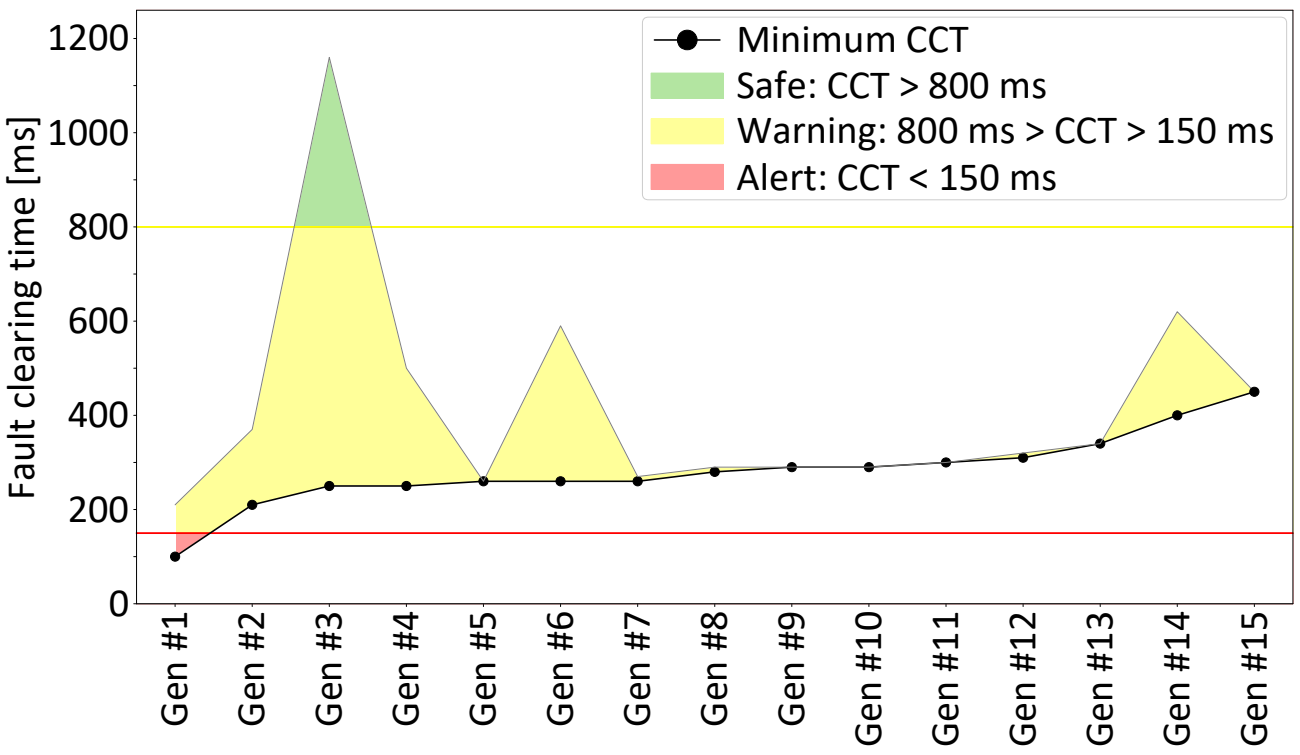

Fig. 5. Example of graphical display of transient stability assessment

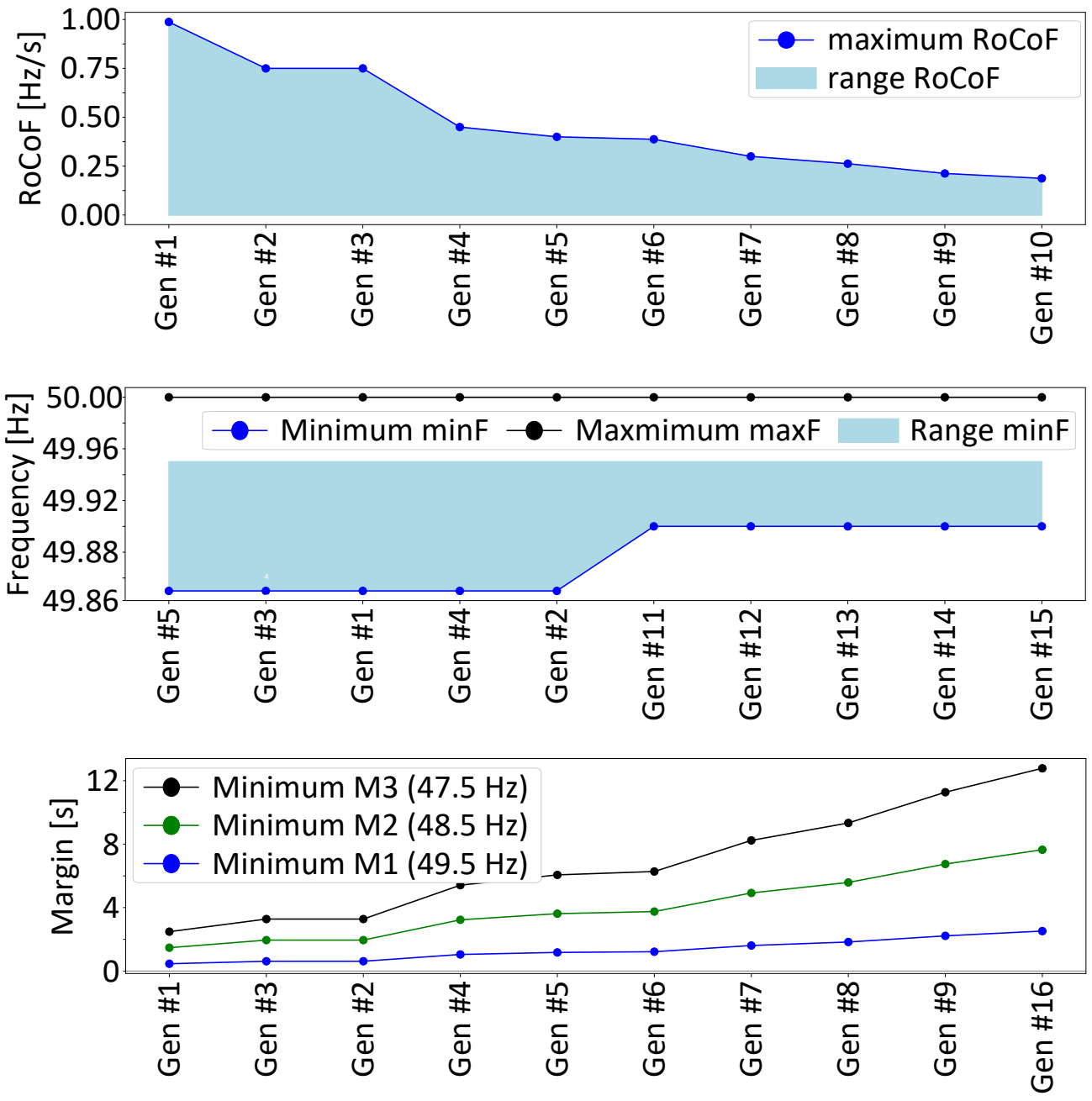

Fig. 6. Example of graphical display of frequency stability assessment

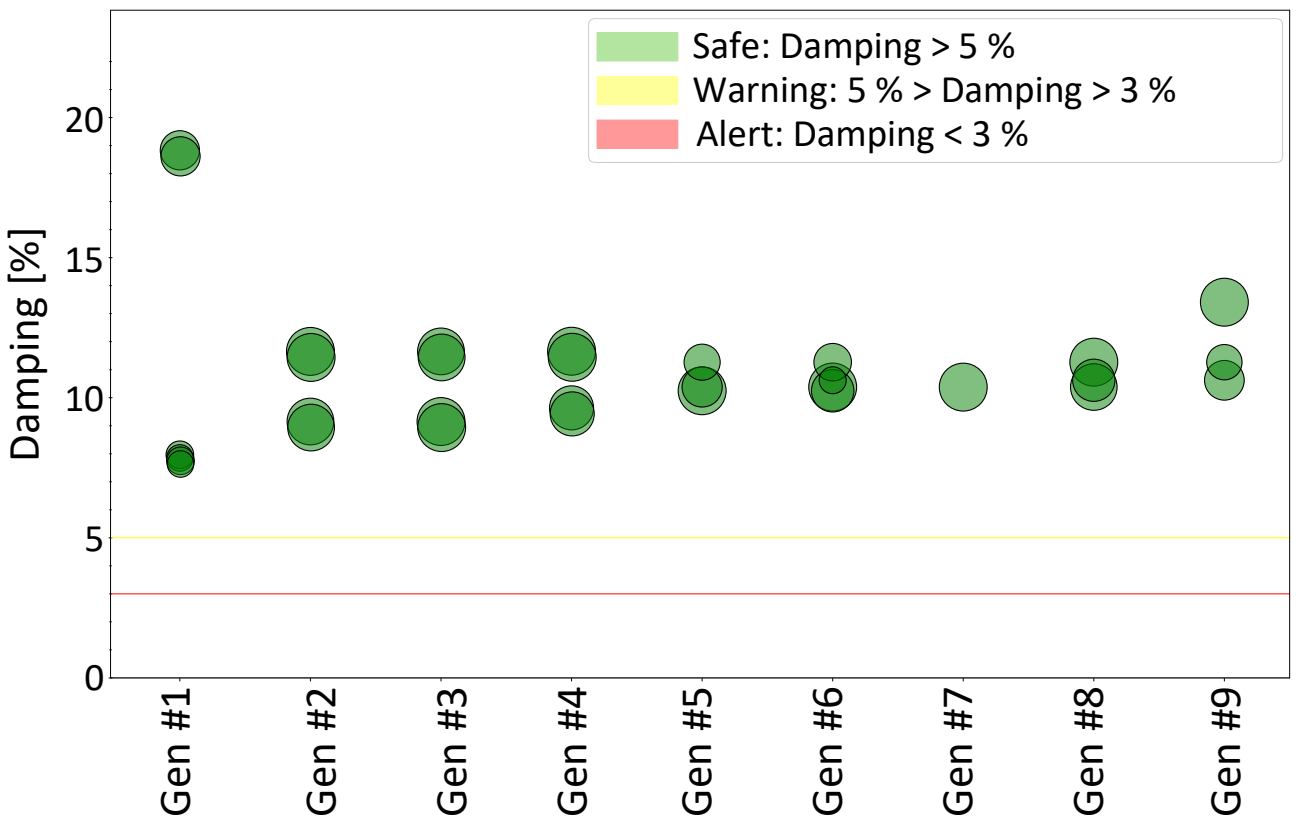

Fig. 7. Example of graphical display of small signal stability assessment

Further (background) information about the value of depicted indices can be accessed by selecting the name of the desired graph element. For TS the duration of the shortest and longest recorded clearing time involving a certain machine, as well as the type, location and nearest terminal of the fault simulated are given. For FS the exact values of the minimum and maximum indicies as well as the generator whose outage caused the occurance of that critcal value are given. For SSS all oscillatory modes where the amplitude of the mode shape element of the generator is at least 0.3 (arbitrary selected threshold) and the involvement of the generator i.e. the participation, controllability and observability vectors are given. Examples of the popup windows presenting extra informaton about TS, FS and SSS are given with Fig. 8, Fig. 9 and Fig. 10 respecticely.

Extra information about Gen #1 X

| | CCT | Max CT |
| --- | --- | --- |
| Clearing Time [ms] | 100.00 | 210.00 |
| Type | Short Circuit at busbar (Self-Cleared) | Short Circuit on line (cleared by switching of the line) |
| Location | Term #1 | Lne #1 - #2 |
| Terminal | Term #1 | Term #1 |

Fig. 8. Example of additional information regarding transient stability assessment involving generator Gen #1

Extra information about Gen #1 X

| | Min | Disconnected Gen Min | Max | Disconnected Gen Max |
| --- | --- | --- | --- | --- |
| Max RoCoF [Hz/s] | 0.0 | Gen #2 | 0.99 | Gen #3 |
| Min frequency [Hz] | 49.85 | Gen #3 | 49.95 | Gen #4 |
| Max frequency [Hz] | 50.0 | Gen #4 | 50.0 | Gen #4 |
| M1 (49.5 Hz) [s] | 0.44 | Gen #3 | / | / |
| M2 (48.5 Hz) [s] | 1.468 | Gen #3 | / | / |
| M3 (47.5 Hz) [s] | 2.48 | Gen #3 | / | / |

Fig. 9. Example of additional information regarding frequency stability assessment involving generator Gen #1

Extra information about Gen #1 X

| Mode | Damping [%] | Real [1/s] | Imag [Hz] | ParMag [%] | ParAng [°] | ConMag [°] | ConAng [°] | ObsMag [%] | ObsAng [°] |
| --- | --- | --- | --- | --- | --- | --- | --- | --- | --- |
| 3 | 7.85 | -0.58 | 7.33 | 30.54 | 10.72 | 0.00 | -144.86 | 0.0146 | -79.47 |
| 0 | 7.96 | -0.32 | 4.05 | 33.32 | 5.26 | 0.00 | -159.34 | 0.1385 | -124.36 |
| 19 | 18.83 | -1.01 | 5.38 | 66.91 | 1.94 | 0.00 | -156.80 | 0.0080 | -76.80 |

Fig. 10. Example of additional information regarding small signal stability assessment involving generator Gen #1

## V. Conclusion and Further Work

The presented DSA tool is by no means a finished product and will be improved upon in the upcoming years. The computational times in Table II. show that the main time investment of the DSA tool are the calculations of different types of stability, especially those involving time domain simulations (TS and FS). To classify it as a real time tool, improvements must be made to the classical DSA approach. We intend to upgrade our current DSA tool with a data base, where stability assessments of past operating states are stored. Machine learning approaches will be applied to handle and manipulate huge amount of associated data. With such database we would be able to train artificial intelligence algorithms, which would predict stability indices at a significantly higher speed. Presentation of this concept is a matter of PhD research and will be made available in our further publications.

We are also aware of the inaccuracies of the approximate machine models in the observability area, which is why we intend to implement a procedure that automatically verifies and improves the dynamic response of the model by adjusting its parameters whenever a contingency occurs in the real-life EPS. We consider such automatized verification of the Slovenian EPS model, most likely based on phasor measurement recordings, as an extremely valuable tool that will increase the DSA accuracy in any given operational state.

## References

[1] UCTE, “FINAL REPORT of the Investigation Comitee on the 28 September 2003 Blackout in Italy,” Brussels. Accessed: Jan. 22, 2025. [Online]. Available: https://eepublicdownloads.entsoe.eu/clean-documents/pre2015/publications/ce/otherreports/20040427_UCTE_IC_Final_report.pdf

[2] UCTE, “Final Report System Disturbance on 4 November 2006,” Brussels. Accessed: Jan. 22, 2025. [Online]. Available: https://eepublicdownloads.entsoe.eu/clean-documents/pre2015/publications/ce/otherreports/Final-Report-20070130.pdf

[3] ENTSO-E, “Continental Europe Synchronous Area Separation on 08 January 2021,” Brussels. Accessed: Jan. 22, 2025. [Online]. Available: https://eepublicdownloads.azureedge.net/clean-documents/SOC%20documents/SOC%20Reports/entso-e_CESysSep_Final_Report_210715.pdf

[4] ENTSO-E, “Continental Europe Synchronous Area Separation on 24 July 2021,” Brussels. Accessed: Jan. 24, 2025. [Online]. Available: https://eepublicdownloads.azureedge.net/clean-documents/Publications/2022/entso-e_CESysSep_210724_02_Final_Report_220325.pdf

[5] “Grid incident in south-eastern part of the Continental Europe power system - Update.” Accessed: Jan. 24, 2025. [Online]. Available: https://www.entsoe.eu/news/2024/07/15/grid-incident-in-south-eastern-part-of-the-continental-europe-power-system-update/

[6] D. Kopse, U. Rudez, and R. Mihalic, “Applying a wide-area measurement system to validate the dynamic model of a part of European power system,” *Electr. Power Syst. Res.*, vol. 119, pp. 1–10, Feb. 2015, doi: 10.1016/j.epsr.2014.08.024.

[7] IEEE, “Dynamic Models for Turbine-Governors in Power System Studies,” 2013. Accessed: Jan. 24, 2025. [Online]. Available: https://site.ieee.org/fw-pes/files/2013/01/PES_TR1.pdf

[8] “IEEE Recommended Practice for Excitation System Models for Power System Stability Studies,” *IEEE Std 4215-2016 Revis. IEEE Std 4215-2005*, pp. 1–207, Aug. 2016, doi: 10.1109/IEEESTD.2016.7553421.

[9] IEEE PES, “Stability definitions and characterization of dynamic behavior in systems with high penetration of power electronic interfaced technologies | IEEE Power & Energy Society Resource Center”, doi: 10.17023/zwwp-vv02.

[10] D. Sodin, R. Ilievska, A. Čampa, M. Smolnikar, and U. Rudez, “Proving a Concept of Flexible Under-Frequency Load Shedding with Hardware-in-the-Loop Testing,” *Energies*, vol. 13, no. 14, Art. no. 14, Jan. 2020, doi: 10.3390/en13143607.

[11] R. Urban, S. Denis, and M. Rafael, “Estimating frequency stability margin for flexible under-frequency relay operation,” *Electr. Power Syst. Res.*, vol. 194, p. 107116, May 2021, doi: 10.1016/j.epsr.2021.107116.

[12] ENTSO-E, “Dynamic Model Of Continental Europe V2,” Brussels, 2024.

[13] ELES, d. o. o., “Sistemska obratovalna navodila za prenosni sistem električne energije Republike Slovenije (PISRS).” Accessed: Jan. 24, 2025. [Online]. Available: https://pisrs.si/pregledPredpisa?id=NAVO1112